\documentclass[11pt]{article}
\usepackage[margin=1in]{geometry}
\usepackage{amsmath,amssymb,amsthm,booktabs}
\usepackage{microtype,tikz}
\usetikzlibrary{arrows.meta}
\usepackage[hidelinks]{hyperref}

\newtheorem{theorem}{Theorem}
\newtheorem{lemma}[theorem]{Lemma}
\newcommand{\sym}{\mathbin{\triangle}}
\newcommand{\own}{\mathsf{in}}
\newcommand{\oth}{\mathsf{out}}
\newcommand{\neu}{\mathsf{idle}}
\definecolor{ink}{RGB}{27,67,102}
\tikzset{
  edge line/.style={draw=black!70,line width=.7pt},
  vertex/.style={circle,draw=black!75,line width=.7pt,fill=white,
    inner sep=0pt,minimum size=16pt,font=\small},
  chosen/.style={vertex,draw=ink,fill=ink,text=white},
  cross edge/.style={draw=ink,line width=.95pt},
  arrow/.style={-{Stealth[length=5pt]},line width=.7pt},
  port/.style={circle,inner sep=0pt,minimum size=5pt,fill=ink},
  bag/.style={draw=black!50,dashed,rounded corners=3pt}
}
\title{\vspace{-2.3em}Shortest Connected-Flip Reconfiguration of Independent Sets\\on Distance-Hereditary Graphs}
\author{Zhihao Yao\\{\normalsize New Jersey Institute of Technology}
\and Sichao Liu\\{\normalsize Independent Researcher}}
\hypersetup{pdftitle={Shortest Connected-Flip Reconfiguration of Independent Sets on Distance-Hereditary Graphs},pdfauthor={Zhihao Yao and Sichao Liu}}
\date{}
\begin{document}
\maketitle
\vspace*{-1.65em}
\begin{abstract}
A set of vertices in a graph is \emph{independent} if no edge joins two vertices in the set.
Given two independent sets in the same graph, we ask how to transform one into the other in as few moves as possible while keeping every intermediate set independent.
One or more vertices may enter or leave the set in a single move, provided we can get from any one of them to any other by following edges through those vertices alone.
We call such a move a \emph{connected flip}.

Cardinal et al.\ left open whether this problem can be solved in polynomial time on distance-hereditary graphs.
In such a graph, deleting vertices preserves the length of a shortest path between any two vertices that remain connected.
We answer their question with an algorithm that constructs a shortest sequence in $O(n^4)$ time, where $n$ is the number of vertices.

When we divide the graph in two, a single flip may affect both sides.
For the edges between the two sides, let $A$ be the set of left endpoints and $B$ the set of right endpoints.
We choose a division, called a \emph{split}, in which every vertex in $A$ is joined to every vertex in $B$.
A flip affecting both sides must then exchange vertices of $A$ for vertices of $B$, or vice versa.
We prove that in every shortest sequence, successive exchanges across a split alternate in direction.
Because of this regularity, we can plan the changes on the two sides separately once we specify how many exchanges occur and in which direction the first exchange takes place.
Each exchange appears in both plans, but the two changes occur simultaneously and therefore constitute a single flip.
\end{abstract}

\section{Introduction}\label{sec:intro}

Consider a graph with four vertices $h,a,b,c$ whose only edges join $h$ to $a$, $b$ and $c$.
A graph of this form is called a \emph{star}, with $h$ as its \emph{center} and $a,b,c$ as its \emph{leaves}.
Starting from the empty set, how many moves do we need to obtain the set of all three leaves?

A move that adds or removes a single vertex is allowed whenever the resulting set is \emph{independent}, meaning that no edge joins two of its vertices.
If we add or remove several vertices at once, the same rule applies, with one further requirement.
We must be able to travel between any two of the vertices involved by following edges without visiting a vertex whose membership stays the same.

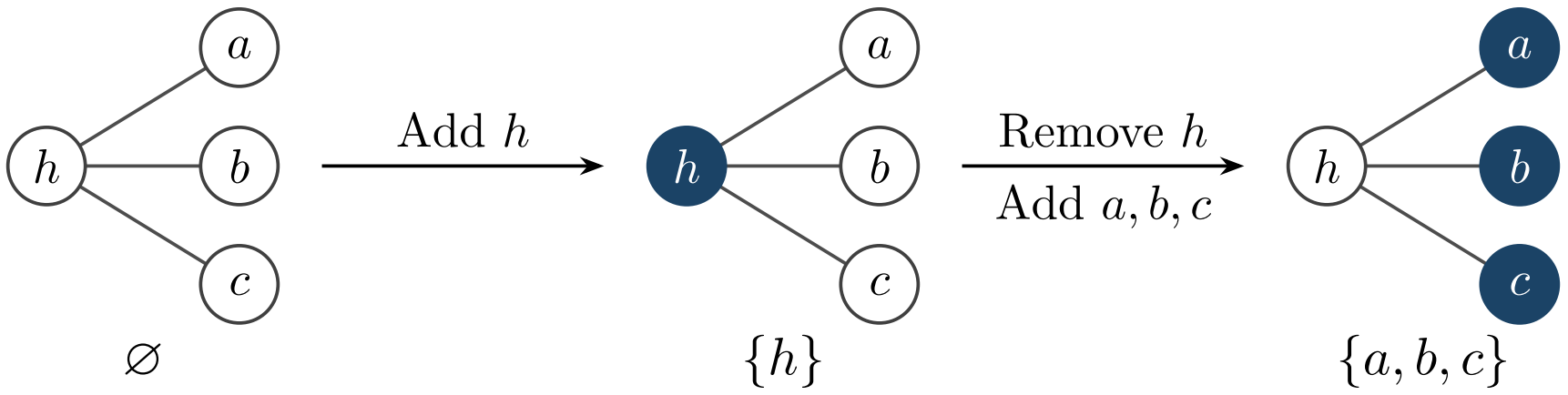
\begin{figure}[htbp]
\centering
\begin{tikzpicture}[x=1cm,y=.86cm]
  \foreach \x/\hub/\leaf in {0/vertex/vertex,4.65/chosen/vertex,9.3/vertex/chosen}{
    \begin{scope}[xshift=\x cm]
      \foreach \y in {1,0,-1}{\draw[edge line] (0,0)--(1.4,\y);}
      \node[\hub] at (0,0) {$h$};
      \foreach \y/\v in {1/a,0/b,-1/c}{\node[\leaf] at (1.4,\y) {$\v$};}
    \end{scope}
  }
\draw[arrow] (2,0)--node[above,font=\small]{Add $h$}(4.05,0);
  \draw[arrow] (6.65,0)--node[above,font=\small]{Remove $h$}node[below,font=\small]{Add $a,b,c$}(8.7,0);
  \node at (.70,-1.65) {$\varnothing$};
  \node at (5.35,-1.65) {$\{h\}$};
  \node at (10,-1.65) {$\{a,b,c\}$};
\end{tikzpicture}
\caption{A shortest sequence on a star. Filled circles show which vertices belong to the current set.}
\label{fig:star}
\end{figure}

We could add the leaves one at a time in three moves.
Adding all three at once is impossible because the only way from one leaf to another runs through $h$, which would stay outside the set.
Figure~\ref{fig:star} shows the shorter sequence our algorithm finds.\footnote{\label{fn:code}Our open-source code and tests (Section~\ref{sec:checks}) are at \url{https://doi.org/10.5281/zenodo.25704310}.}
We first add $h$, then replace it with all three leaves. Removing $h$ in the second move lets us use its edges to connect them.

\subsection{The problem}

Throughout the paper, $G=(V,E)$ is a finite undirected graph with vertex set $V$ and edge set $E$.
Each edge joins two distinct vertices, and there is at most one edge between any pair.
Two vertices joined by an edge are \emph{adjacent}, or \emph{neighbors}.
At each step, the current set, called the \emph{state}, is an independent set $S\subseteq V$, so no two vertices of $S$ are adjacent.
The graph stays fixed as we change the set.

The two rules in our earlier example apply to different sets of vertices.
In the second move of Figure~\ref{fig:star}, we test independence separately on $\{h\}$ and $\{a,b,c\}$.
To test whether we can make the change in one move, we consider all four vertices together.

A \emph{path} is a sequence of distinct vertices in which each consecutive pair shares an edge.
Its length is the number of edges along the path.
A nonempty graph is \emph{connected} if there is a path between every pair of its vertices, so a graph consisting of a single vertex is connected.

Let $U$ be any subset of the vertex set $V$, written $U\subseteq V$.
The \emph{induced subgraph} $G[U]$ consists of the vertices in $U$ and all edges of $G$ with both endpoints in $U$.
A path in $G[U]$ therefore stays entirely within $U$.

For a move from an independent set $S$ to another independent set $T$, the vertices we need to test are precisely those whose membership changes.
The symbol $\setminus$ denotes \emph{set difference}, so $S\setminus T$ consists of the vertices in $S$ that are absent from $T$.
We remove the vertices in $S\setminus T$ and add those in $T\setminus S$.
Together they form the \emph{symmetric difference}
\[
 S\sym T=(S\setminus T)\cup(T\setminus S).
\]
The move from $S$ to $T$ is a \emph{connected flip}, or simply a \emph{flip}, exactly when $S\ne T$ and $G[S\sym T]$ is connected.
For instance, in Figure~\ref{fig:star} the attempted move from $\varnothing$ to $\{a,b,c\}$ fails because $G[\{a,b,c\}]$ has three vertices and no edges.

Given two independent sets $I$ and $J$, a \emph{reconfiguration sequence} is a list of independent sets
\[
 I=S_0,S_1,\ldots,S_m=J
\]
in which each successive pair differs by a flip.
Cardinal et al.~\cite{cardinal} call the problem of finding a shortest such sequence \emph{SymISR}.
There is no restriction on the size of an intermediate set or on how often a vertex can enter or leave the set.

A simple way to reach $J$ is to remove the vertices in $I\setminus J$ one at a time and then add the vertices in $J\setminus I$ one at a time.
Every set during the removals is a subset of $I$, and every set during the additions is a subset of $J$, so independence holds throughout.
Writing $n=|V|$, we obtain an upper bound on the length of a shortest sequence,
\begin{equation}\label{eq:budget}
 L=|I\sym J|\le n .
\end{equation}
For the star, this gives $L=3$, whereas the sequence in Figure~\ref{fig:star} needs only two flips because it uses $h$ temporarily.

\subsection{The size of the search and our result}

One way to find a shortest sequence is to build a second graph, called the \emph{reconfiguration graph}.
Its nodes are the independent sets of $G$, and two nodes are adjacent if a single flip takes one set to the other.
A shortest path from $I$ to $J$ in this graph gives the desired sequence, but even listing its nodes can take exponential time.
For example, in a star with $n-1$ leaves, each of the $2^{n-1}$ subsets of the leaves is an independent set because no two leaves share an edge.

Cardinal et al.~\cite{cardinal} prove that deciding whether two flips suffice is NP-complete even for graphs that can be drawn without edges crossing and in which each vertex has at most a constant number of neighbors.
They also show that finding a shortest sequence is NP-hard on \emph{split graphs}, in which the vertices can be partitioned into an independent set and a \emph{clique} (a set of pairwise adjacent vertices).

Their polynomial-time algorithms cover block graphs, cographs and bipartite chain graphs.\footnote{A connected block graph can be built from cliques by attaching each new clique at one existing vertex.
A cograph has no four vertices whose induced subgraph is a path of three edges.
In a bipartite chain graph, the vertices can be divided into two independent sets so that on each side the sets of neighbors are nested under inclusion.}
They ask whether SymISR can also be solved in polynomial time on the broader class of distance-hereditary graphs~\cite[Section~6]{cardinal}.

The \emph{distance} between two vertices joined by a path is the length of a shortest such path.
A graph is \emph{distance-hereditary} if deleting any set of vertices and their incident edges preserves the distance between every pair of vertices that remain connected~\cite{bandelt}.
For example, a \emph{tree} is a graph with exactly one path between any two vertices.
If two vertices stay connected after a deletion, their unique path must have survived, so every tree is distance-hereditary.
For an example where the property fails, consider the cycle $1,2,3,4,5,1$ with no further edges.
The distance from $1$ to $3$ is two, but deleting $2$ leaves only the path $1,5,4,3$, of length three.

The following theorem answers the question of Cardinal et al.

\begin{theorem}\label{thm:main}
Given an $n$-vertex distance-hereditary graph $G$ and two independent sets $I$ and $J$, one can compute the minimum number of connected flips from $I$ to $J$ and return a sequence attaining this minimum in $O(n^4)$ time.
\end{theorem}

\paragraph{How we divide the work.}
Suppose we try to solve the example in Figure~\ref{fig:star} by considering the center and the leaves separately.
From the perspective of the leaves, the second flip adds three vertices with no edges between them.
We would reject this step if we looked only at the leaves, even though removing the center in the same flip makes the change connected.

The problem, then, is to determine which changes on opposite sides of a partition can be made together.
In the star, removing the center and adding the leaves form a single exchange across the partition.
For a particular kind of partition called a \emph{split}, we show that such exchanges must alternate in direction in any shortest sequence (Section~\ref{sec:normal}).
This lets us build a table for each side that records how many flips it needs on its own for each possible pattern of exchanges (Section~\ref{sec:tables}).
On a distance-hereditary graph, these splits fit together in a tree, so we can compute each table from the tables for smaller parts of the graph (Sections~\ref{sec:split} and~\ref{sec:dp}).
This method of solving smaller problems once and reusing their answers is known as dynamic programming.

\paragraph{Geometric interpretation.}
We can represent an independent set $S$ by a vector with one coordinate per vertex, equal to one for vertices in $S$ and zero for vertices outside $S$.
The convex hull of these vectors, the smallest convex set containing them, is the \emph{independent-set polytope}.
Each vector is a vertex of the polytope, since a weighted average of distinct zero-one vectors with positive weights has a fractional coordinate.
Two such vertices share a polytope edge precisely when the sets differ by a connected flip~\cite{chvatal,cardinal}.
The algorithm in Theorem~\ref{thm:main} therefore finds a shortest path along the edges of the polytope given just $G$, $I$ and $J$.

\section{Flips across a split}\label{sec:normal}

The \emph{connected component} of a vertex $v$ consists of $v$ and every vertex reachable from $v$ by a path.
Since the vertices added or removed in a flip must be connected, they all belong to the same component.
If we follow only the flips in one component, we obtain a sequence for that component alone, so every solution uses at least as many flips there as a shortest such sequence.
Conversely, we can perform shortest sequences for the components one after another, and hence the minimum lengths add.

The empty graph requires no flip, and a component consisting of one vertex requires at most one.
For the rest of the construction, we work in a connected graph with at least two vertices.
When this graph is a component, $I$ and $J$ denote the restrictions of the two sets to it, and $n$ and $L$ refer to this component alone.

\subsection{Cuts, frontiers and splits}

A partition of the vertices into two nonempty sets $X$ and $Y$ is called a \emph{cut}.
Once we know which vertices of $X$ belong to an independent set $S$, we can rule out every vertex in $Y$ that has a neighbor in $S\cap X$.

We call the set of all vertices of $X$ with a neighbor in $Y$ the \emph{frontier} of $X$, denoted by $A$.
Similarly, the frontier $B$ of $Y$ consists of its vertices with a neighbor in $X$.
Both frontiers stay fixed as $S$ changes.
We say that $S$ \emph{meets} $A$ if it contains at least one vertex of $A$, and that it \emph{avoids} $A$ if it contains none.

A cut in which every vertex of $A$ is adjacent to every vertex of $B$ is called a \emph{split}.
The edges between $A$ and $B$ form a \emph{complete join}.
We allow either side of a split to consist of a single vertex.

\begin{figure}[htbp]
\centering
\begin{tikzpicture}[x=1cm,y=1cm]
  \draw[bag] (-4.6,-1.27) rectangle (-.52,1.27);
  \draw[bag] (.52,-1.27) rectangle (4.6,1.27);
  \node at (-3.75,.76) {Side $X$};
  \node at (3.75,.76) {Side $Y$};
  \draw[edge line] (-3.55,-.60)--(-1.22,.60) (1.22,-.60)--(3.55,-.60);
  \foreach \y in {-.60,.60}{\foreach \z in {-.60,.60}{\draw[cross edge] (-1.22,\y)--(1.22,\z);}}
  \node[vertex] at (-3.55,-.60) {$x$};
  \node[vertex] at (3.55,-.60) {$y$};
  \foreach \y/\i in {.60/1,-.60/2}{
    \node[vertex] at (-1.22,\y) {$a_{\i}$};
    \node[vertex] at (1.22,\y) {$b_{\i}$};
  }
  \node[below,font=\small] at (-1.6,-1.34) {$A=\{a_1,a_2\}$};
  \node[below,font=\small] at (1.6,-1.34) {$B=\{b_1,b_2\}$};
\end{tikzpicture}
\caption{A split with two vertices on each frontier. All four edges between $A$ and $B$ are present. Neither $x$ nor $y$ has a neighbor across the cut.}
\label{fig:split}
\end{figure}
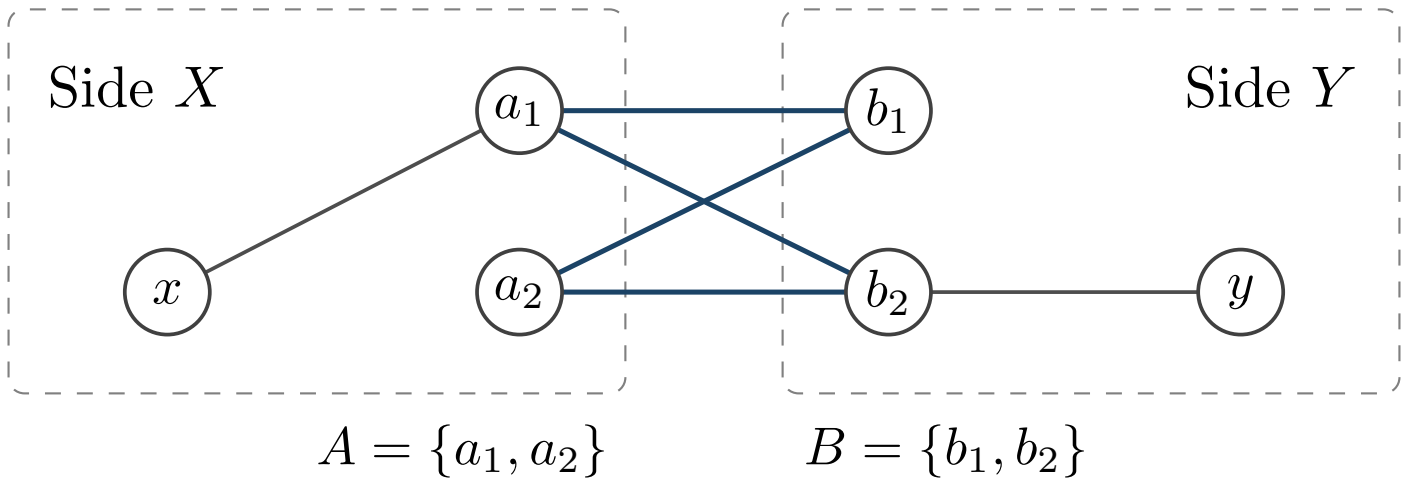

In Figure~\ref{fig:split}, for instance, any independent set containing $a_1$ must exclude both $b_1$ and $b_2$.
Including $a_2$ imposes the same restriction, whereas including $x$ rules out no vertex of $Y$.
In general, every independent set $S$ satisfies
\[
   S\cap A=\varnothing \quad\text{or}\quad S\cap B=\varnothing
   \quad\text{(possibly both).}
\]
Thus $S$ may contain vertices on both sides, as $\{x,y\}$ does in the figure, but it can meet at most one of the two frontiers.

The distinction between a \emph{split} and a \emph{split graph} is visible in Figure~\ref{fig:split}.
The partition into $X$ and $Y$ is a split because all four edges between the frontiers are present.
For the graph to be a split graph, however, its vertices would have to admit a partition into a clique and an independent set.
A clique can contain at most one of $a_1,a_2$ and at most one of $b_1,b_2$.
That leaves at least one vertex from each frontier outside the clique, and those two vertices are adjacent.
The graph in Figure~\ref{fig:split} is therefore not a split graph.

\subsection{Flips that cross a split}

A flip \emph{crosses} the split if it changes the membership of at least one vertex on each side.
The crossing from $\{a_1,a_2\}$ to $\{b_1,b_2\}$ in Figure~\ref{fig:split} illustrates two properties that we will use separately.
First, the edges across the split connect the four changed vertices even though the two on each side are nonadjacent.
Second, the flip removes both vertices of $A$ from the current set and replaces them with vertices of $B$.

\paragraph{How the pieces connect.}
Let $D$ be the set of vertices changed by a crossing.
Each connected component of $G[D\cap X]$ must contain a vertex of $A$.
Otherwise it would have no edge to $D\cap Y$ and no edge to any other component in $D\cap X$, although $G[D]$ is connected.
The same holds for $Y$ and $B$.
Conversely, suppose both $D\cap X$ and $D\cap Y$ are nonempty and every component on each side meets its frontier.
Because all edges between $A$ and $B$ are present, each component on one side has an edge to every component on the other, so $G[D]$ is connected.

\paragraph{The direction of a crossing.}
If a flip from $S$ to $T$ crosses the split, the preceding argument shows that $S\sym T$ contains at least one vertex of $A$ and at least one vertex of $B$.
Since neither $S$ nor $T$ can meet both frontiers, one of these sets must meet $A$ and the other must meet $B$.
We write $A\to B$ if $S$ meets $A$ and $T$ meets $B$.
In this case, the flip removes every vertex of $S\cap A$ and adds the vertices of $T\cap B$.
We write $B\to A$ in the reverse case.
The direction describes what happens on the frontiers, even when the flip also changes membership elsewhere.

For block graphs, Cardinal et al.~\cite[Section~4.2]{cardinal} reorder flips so that removing one vertex of a clique and adding another can occur in a single flip.
Since any two vertices of a clique are adjacent, at most one of them can belong to the current independent set.
We extend this argument to arbitrary splits, where a frontier may contribute several vertices to the set and the change on either side may be disconnected, as in Figure~\ref{fig:split}.
The complete join explains how the two changes can form a single flip.
To combine entire sequences, we must also decide which changes to pair.

\subsection{Alternating directions in a shortest sequence}

Could two successive crossings both go from $A$ to $B$?
Immediately after the first crossing, the current set meets $B$, whereas just before the second, it would have to meet $A$.
We show that whenever the set changes from meeting one frontier to meeting the other without a crossing, we can save a flip.

In Figure~\ref{fig:split}, for instance, we can go from $\{a_2\}$ to $\{y,b_1\}$ in three flips without crossing the split.
\[
 \{a_2\}\ \longrightarrow\ \varnothing\
 \longrightarrow\ \{y\}\ \longrightarrow\ \{y,b_1\}.
\]
Since $y$ has no neighbor across the cut, we can add it before we remove $a_2$.
This brings the removal of $a_2$ next to the addition of $b_1$, and the edge between them lets us combine the two changes into one flip.
We obtain the shorter sequence
\[
 \{a_2\}\ \longrightarrow\ \{a_2,y\}\ \longrightarrow\ \{y,b_1\}.
\]
The next lemma shows that the same saving is possible even if many flips intervene.

\begin{lemma}\label{lem:handoff}
Fix a split with frontiers $A$ and $B$, and consider any consecutive portion of a shortest sequence in which no flip crosses the split.
Either every set in that portion avoids $A$ or every set in that portion avoids $B$.
\end{lemma}

\begin{proof}
Suppose that some set in this portion of the sequence meets $A$ and another meets $B$.
If we temporarily omit all sets that avoid both frontiers, each remaining set meets exactly one frontier.
Since both frontiers occur in this shortened list, there must be two consecutive sets $S$ and $T$ that meet different frontiers.
By interchanging the names of the sides if necessary, we may assume that $S$ meets $A$ and $T$ meets $B$.

In the original sequence, let $p$ be the flip immediately after $S$ and $q$ the flip that produces $T$.
No flip in this portion crosses the split, so $S$ cannot change to $T$ in a single flip.
Every intervening set avoids both frontiers.
It follows that $p$ removes all vertices of $S\cap A$ and acts only in $X$, while $q$ adds the vertices of $T\cap B$ and acts only in $Y$.

We can bring $p$ and $q$ together by moving the intervening flips in $Y$ to just before $p$ and those in $X$ to just after $q$.
We preserve the order of the flips within each side, so all states on that side remain independent.
The $Y$-flips we moved keep the set disjoint from $B$ while it still meets $A$.
Likewise, the $X$-flips keep it disjoint from $A$ once it meets $B$.
This rules out a violation of independence across the split.
Each flip still changes exactly the same vertices, so its connectivity is preserved as well.

Now $p$ and $q$ are consecutive, and the two sets of vertices they change are disjoint because the flips act on opposite sides.
The first set contains a vertex of $A$ and the second contains a vertex of $B$, so an edge joins the two connected sets.
Their union is precisely the symmetric difference between the state before $p$ and the state after $q$.
We can therefore replace $p$ and $q$ by one flip, contradicting minimality.
\end{proof}

It follows that after an $A\to B$ crossing, the next crossing, if any, must go from $B$ to $A$.
Indeed, the first set after the crossing meets $B$, so by Lemma~\ref{lem:handoff}, all sets up to the next crossing avoid $A$.
The same reasoning applies in the other direction.
For example, if there are three crossings and the first goes from $A$ to $B$, then their directions must be
\[
      A\to B,\qquad B\to A,\qquad A\to B .
\]
This order is fixed even though the individual vertices involved in each crossing may vary.

\section{How to combine the two sides of a split}\label{sec:tables}

To see what the two sides must agree on, we record the changes in $X$ and $Y$ in separate lists.
A flip confined to one side appears only in that side's list, whereas a crossing appears in both.
Each list records only its own part of the crossing.
The alternation proved in Section~\ref{sec:normal} lets us match the two parts of each crossing and recover a sequence on the whole graph.

\subsection{Permission to use a frontier}\label{sec:permit}

In the star of Figure~\ref{fig:star}, take $X=\{h\}$ and $Y=\{a,b,c\}$.
Every leaf is adjacent to $h$, so here $A=X$ and $B=Y$.
Both solutions in the introduction start with the empty set.
The three-flip solution begins by adding a leaf, whereas the two-flip solution begins by adding the center.
We therefore need a way to express which frontier the set \emph{may} meet even when it currently meets neither.

We divide the states of a shortest sequence into intervals by putting a break at each crossing.
In the two-flip sequence of Figure~\ref{fig:star}, the first interval consists of $\varnothing,\{h\}$ and the second consists of $\{a,b,c\}$ alone.
By Lemma~\ref{lem:handoff}, if any state in an interval meets $A$, every state in that interval avoids $B$.
In this case, we say that $X$ has \emph{permission} throughout the interval, even at states that contain no vertex of $A$.
We assign permission to $Y$ in the same way if any state meets $B$.

If there is a crossing, each interval begins just after a crossing or ends just before one, so at least one state in each interval meets a frontier.
If there are no crossings, a single interval covers the whole sequence and every state might avoid both frontiers.
We use three symbols to describe the possibilities from the viewpoint of $X$.
\begin{center}
\begin{tabular}{@{}cl@{}}
\toprule
Symbol & Restriction on the current set $S$\\
\midrule
$\own$ & $S$ may meet $A$ and must avoid $B$.\\
$\oth$ & $S$ may meet $B$ and must avoid $A$.\\
$\neu$ & $S$ avoids both $A$ and $B$ throughout the sequence.\\
\bottomrule
\end{tabular}
\end{center}
The symbols $\own$ and $\oth$ indicate whether the permitted frontier lies inside or outside $X$.
Both allow the current set to avoid both frontiers temporarily.
The third case, called \emph{idle}, rules out crossings altogether.

Since $\own$ on one side means $\oth$ on the other, the two sides describe the same interval by complementary symbols.
Writing $\bar o$ for the symbol on $Y$ when $X$ has symbol $o$, we have
\[
 \overline{\own}=\oth,\qquad
 \overline{\oth}=\own,\qquad
 \overline{\neu}=\neu.
\]
Each crossing interchanges $\own$ and $\oth$.
Consequently, an initial symbol $o$ and a crossing count $k$ determine the permissions of $X$ in all $k+1$ intervals.
They take the successive values $o,\bar o,o,\ldots$.
For example, with $o=\own$ and $k=2$, the first crossing goes from $A$ to $B$ and the second from $B$ to $A$.
Even when $k=0$, the initial symbol still specifies which frontier, if either, the set may meet.

\subsection{The projection onto one side}\label{sec:local}

We \emph{project} a sequence onto $X$ by intersecting each state with $X$ and omitting consecutive repetitions.
This removes exactly the flips confined to $Y$.
For each remaining step, we record whether the flip was confined to $X$ or crossed the split.
We call the resulting list the \emph{projection} onto $X$.

For the two-flip solution on the star, the two projections line up as follows.
A dash means that the side has no change to record.
\begin{center}
\begin{tabular}{@{}lll@{}}
\toprule
Flip in the full graph & Change on $\{h\}$ & Change on $\{a,b,c\}$\\
\midrule
$\varnothing\to\{h\}$ & $\varnothing\to\{h\}$ & ---\\
$\{h\}\to\{a,b,c\}$ & $\{h\}\to\varnothing$ & $\varnothing\to\{a,b,c\}$\\
\bottomrule
\end{tabular}
\end{center}
The right column of the second row adds three pairwise nonadjacent vertices. This step is possible because the middle column removes $h$ in the same flip.

To compute a solution, we must be able to describe one column before we know the other.
A \emph{local sequence} on $X$ starts at $I\cap X$, ends at $J\cap X$ and consists of independent sets of $G[X]$.
Each state has a permission symbol, and a state with symbol $\oth$ or $\neu$ must avoid $A$.
There are two kinds of steps.

\paragraph{An internal flip} changes a nonempty connected set of vertices in $G[X]$ while keeping the permission fixed.
The change is a legal flip on its own.

\paragraph{A partial flip} is the part of a crossing that takes place on $X$.
Its set of changed vertices must be nonempty, and each connected component of this set in $G[X]$ must meet $A$.
A partial flip also switches the permission.
A step from $\own$ to $\oth$ must take a set that meets $A$ to one that avoids $A$.
A step from $\oth$ to $\own$ must do the reverse.
A state with symbol $\neu$ allows no partial flip.

\medskip
The two properties of crossings proved in Section~\ref{sec:normal} show that the projection of a shortest sequence satisfies these rules.
The permission symbols come from Section~\ref{sec:permit}.
In particular, a flip outside $X$ can be omitted without losing a change of permission.

\subsection{Matching partial flips in order}\label{sec:pair}

Two local sequences on $X$ and $Y$ can always be combined if they start with complementary permissions and have the same number $k$ of partial flips.
For each $j=1,\ldots,k$, we combine the $j$th pair of partial flips in two steps.
\begin{enumerate}
\item We perform all remaining internal flips that precede the $j$th partial flip on $X$, and then do the same on $Y$.
\item We perform the $j$th partial flips on $X$ and $Y$ together as one crossing.
\end{enumerate}
After the last crossing, we perform any remaining internal flips on the two sides.
When $k=0$, all flips are internal, so the two sequences can simply run one after the other.

Why can we let one side wait while the other makes its internal flips?
Until the next pair of partial flips, the permissions stay complementary, so the combined set avoids at least one frontier.
Independence holds within each side by construction, and no edge across the split can have both ends in the combined set.
At the paired step, every changed component on each side meets its frontier.
The complete join therefore connects the combined change.
Both permissions switch together, so we may repeat the argument.

If the local sequences use $c_X$ and $c_Y$ internal flips, the combined length is
\[
                         c_X+c_Y+k .
\]
It therefore suffices to match complementary initial permissions and equal numbers of partial flips.
There is no need to specify how many internal flips occur between two crossings or which individual frontier vertices belong to the set.

\subsection{Cost tables for the two sides of a split}\label{sec:requirements}

For each side $X$, we use a table with one row for each initial permission $o$ and one column for each possible number $k$ of partial flips.
The entry $F_X(o,k)$ records the least number of \emph{internal} flips among the local sequences the algorithm constructs for row $o$ and column $k$.
We leave partial flips out of this cost because each pair will count as one crossing when the two sides are combined.
If the algorithm constructs no sequence for a given entry, we assign that entry the value $+\infty$.

In a projection, each internal or partial flip comes from a different flip of the full sequence.
If the projection of a shortest sequence has $c$ internal flips and $k$ partial flips, then $c+k\le L$ by~\eqref{eq:budget}.
We therefore need only the columns $0\le k\le L$ and can discard any candidate with $c+k>L$.

For the star in Figure~\ref{fig:star}, the following comparison separates the flips confined to either side from those that cross the split.
\begin{center}
\begin{tabular}{@{}lrrrr@{}}
\toprule
First vertex added & Flips at $h$ alone & Flips on leaves alone & Crossings & Total\\
\midrule
A leaf & 0 & 3 & 0 & 3\\
The center & 1 & 0 & 1 & 2\\
\bottomrule
\end{tabular}
\end{center}
In the second row, the internal cost for the three leaves is $0$ because they all enter the set in the crossing.

Each cost table $F_X$ has only three rows and $L+1$ columns, yet many different sequences can contribute to a single entry.
For instance, on the side $Y=\{a,b,c\}$ of the star, all six orders of adding the leaves one at a time give the same cost $3$ for $F_Y(\own,0)$.
For a star with $r$ leaves, there are $r!$ such orders.
We avoid enumerating these sequences by computing the table for each larger part from the tables for its two smaller parts.

This approach must satisfy two requirements.
Every finite entry must be attained by a local sequence.
In addition, if a shortest sequence on the full graph projects onto $X$ with indices $(o,k)$, then $F_X(o,k)$ must be at most the number of internal flips in that projection.
Section~\ref{sec:split} describes how we choose the smaller parts, and Section~\ref{sec:dp} gives the computation and proves both requirements.

\section{Split trees for distance-hereditary graphs}\label{sec:split}

The argument in Section~\ref{sec:pair} applies to every split.
For a distance-hereditary graph, we can organize the splits we need in a tree that lets us start at individual vertices and repeatedly combine two smaller parts~\cite{bandelt,gioan}.

\subsection{Reading a graph from a tree}\label{sec:pathtest}

We will use two graphs for different purposes.
The original graph $G$ determines which vertices can belong to the same independent set and which changes are connected.
A separate tree $T$ specifies the order in which we combine parts of $G$.

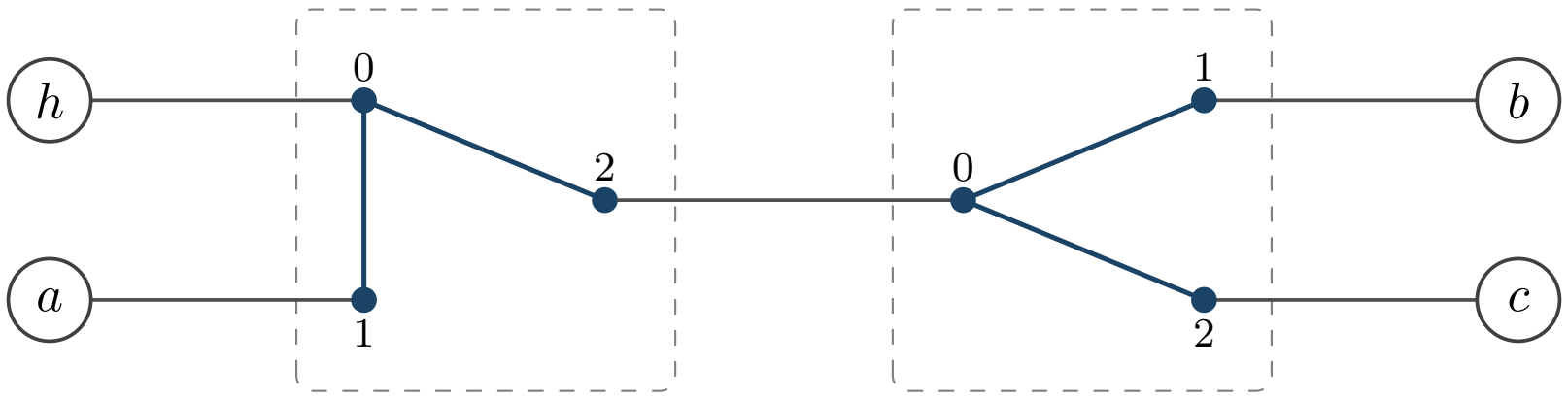
\begin{figure}[htbp]
\centering
\begin{tikzpicture}
  \draw[bag] (-3.32,-1.30) rectangle (-.74,1.30);
  \draw[bag] (.74,-1.30) rectangle (3.32,1.30);
  \draw[edge line] (-5,.68)--(-2.86,.68) (-5,-.68)--(-2.86,-.68)
        (-1.22,0)--(1.22,0) (2.86,.68)--(5,.68) (2.86,-.68)--(5,-.68);
  \draw[cross edge] (-2.86,-.68)--(-2.86,.68)--(-1.22,0)
      (2.86,.68)--(1.22,0)--(2.86,-.68);
  \foreach \x in {-2.86,2.86}{
    \foreach \y in {-.68,.68}{\node[port] at (\x,\y) {};}}
  \foreach \x in {-1.22,1.22}{\node[port] at (\x,0) {};}
  \foreach \s in {-1,1}{
    \node[above,font=\scriptsize] at (\s*1.22,0) {$\ifnum\s=-1 2\else 0\fi$};
    \node[above,font=\scriptsize] at (\s*2.86,.68) {$\ifnum\s=-1 0\else 1\fi$};
    \node[below,font=\scriptsize] at (\s*2.86,-.68) {$\ifnum\s=-1 1\else 2\fi$};}
  \node[vertex] at (-5,.68) {$h$};
  \node[vertex] at (-5,-.68) {$a$};
  \node[vertex] at (5,.68) {$b$};
  \node[vertex] at (5,-.68) {$c$};
\end{tikzpicture}
\caption{A tree representing the star in Figure~\ref{fig:star}. Each dashed box is one internal node. Dots inside a box are ports, numbered separately in each box. Lines inside a box are edges of its label. Lines outside the boxes are tree edges.}
\label{fig:tree}
\end{figure}

A \emph{leaf} of a tree is a node with just one neighbor. All other nodes are \emph{internal}.
In $T$, there is one leaf for each vertex of $G$.
Thus even the center $h$ of our original star is a leaf of $T$ in Figure~\ref{fig:tree}.
The internal nodes of $T$ do not represent additional vertices of $G$.

At an internal node, the tree edges incident with it lead to different branches.
To specify which branches can have edges of $G$ between them, we attach a small auxiliary graph $H$ to the node.
We call $H$ its \emph{label}. Its vertices, called \emph{ports}, correspond one to one to the tree edges at that node.
For example, the three ports of the left box in Figure~\ref{fig:tree} lead to the branches containing $\{h\}$, $\{a\}$ and $\{b,c\}$.

To determine whether two vertices of $G$ are adjacent, we follow the unique path in $T$ between their leaves.
At each internal node along this path, we check whether the two ports used by the path share an edge in the node's label.
The two vertices are adjacent in $G$ if and only if this condition holds at every internal node on the path.
We refer to this criterion as the \emph{path test}~\cite{gioan}.

For instance, the path from $h$ to $b$ uses ports $0,2$ in the left box and ports $0,1$ in the right box.
Both pairs share a label edge, so $h$ and $b$ are neighbors in $G$.
The path from $a$ to $b$ uses ports $1,2$ in the left box.
Those ports can reach one another through port $0$, but they share no edge.
Thus $a$ and $b$ are not neighbors in $G$.

\paragraph{The split defined by a tree edge.}
Removing an edge of $T$ divides the tree into two components and thus partitions the original leaves into two sets.
This gives a cut of $G$.
On each side, we consider the leaves whose paths to the removed edge pass the test at every internal node along the way.
A leaf that fails a test has no neighbor across the cut.
If two leaves on opposite sides pass all their tests, their paths fit together to form a path that passes the test everywhere, so the two vertices are adjacent in $G$.
Since $G$ is connected, at least one edge crosses the cut.
It follows that the leaves passing all their tests are precisely the two frontiers and that the cut is a split.
We call such a representation a \emph{split tree}.

\paragraph{Edges between branches.}
At one internal node with label $H$, let $X_i$ be the set of leaves in the branch at port $i$.
Let $A_i$ be the frontier of $X_i$ in the split separating it from all remaining leaves.
If ports $i$ and $j$ are neighbors in $H$, the path test gives a complete join between $A_i$ and $A_j$.
If the ports are nonadjacent, there is no edge of $G$ between $X_i$ and $X_j$.
It follows that the frontier on the side opposite $X_i$ is the union of the frontiers of the branches at ports adjacent to $i$.
Writing $ij$ for the edge joining $i$ and $j$, this union is
\begin{equation}\label{eq:opposite}
              \bigcup_{j:\,ij\in E(H)} A_j .
\end{equation}
For example, opposite the branch $\{a\}$ in the left box, only $h$ belongs to the frontier, since port $1$ is adjacent only to port $0$.

\subsection{Building the tree}\label{sec:build}

We construct the tree by reversing a sequence of vertex deletions. Two types of vertices are useful for this purpose.
A \emph{pendant vertex} of $G$ has just one neighbor.
Two vertices are \emph{twins} if, apart from each other, they have exactly the same neighbors.
Adjacent twins are called \emph{true twins} and nonadjacent twins \emph{false twins}.
Any two leaves of the original star are false twins.

By a characterization of distance-hereditary graphs~\cite{bandelt,gioan}, we can reduce a connected graph in this class to a single edge by repeatedly deleting a pendant vertex or one member of a pair of twins.
Deleting a pendant vertex preserves connectivity because it cannot lie inside a path between two remaining vertices.
When we delete a twin, we can reroute paths through the surviving twin and drop any repetitions.
In both cases, the remaining graph is connected and still distance-hereditary, so we may continue with any available deletion.

To build $T$, we start with the last edge and undo the deletions in reverse order.
When we restore a vertex $u$, let $v$ denote its surviving neighbor in the pendant case and its surviving twin otherwise.
We replace the leaf representing $v$ by an internal node with three ports.
Ports $u$ and $v$ lead to new leaves representing the two vertices, while port $r$ leads back to the old tree.
The label is either a triangle (all three pairs joined) or a path of two edges, as shown below.
\begin{center}
\begin{tabular}{@{}lll@{}}
\toprule
Restored vertex $u$ & Label & Edges of the label\\
\midrule
True twin of $v$  & Triangle & $uv,ur,vr$\\
False twin of $v$ & Path with center $r$ & $ur,vr$\\
Pendant at $v$    & Path with center $v$ & $uv,vr$\\
\bottomrule
\end{tabular}
\end{center}
In each case, $vr$ lets $v$ keep all its old neighbors.
The edge $ur$ gives $u$ those same neighbors in the two twin cases.
The edge $uv$ makes $u$ and $v$ adjacent precisely in the true-twin and pendant cases.
No path between two other leaves is affected.
Thus each restoration preserves the path test for the enlarged graph.
After all $n-2$ restorations, $T$ has $n-2$ internal nodes.

To implement the deletions, we use an adjacency matrix with a one in position $(u,v)$ when $u$ and $v$ are adjacent and a zero otherwise.
With $q$ vertices left, we can test a pair for twins by comparing the two rows outside the columns of the pair in $O(q)$ time.
Trying all pairs and scanning for a row with a single one costs $O(q^3)$ time.
Summing over $q$ gives $O(n^4)$ time, including the simpler reverse construction.

\subsection{Permissions at neighboring ports}\label{sec:ports}

Since Lemma~\ref{lem:handoff} holds for every split, we can use a single shortest sequence to assign permissions at all tree edges simultaneously.
At an internal node, we use $o_i$ to denote the permission for the branch $X_i$ at port $i$.
Thus $o_i=\own$ means that the current set may meet $A_i$, while $o_i=\oth$ means that it must avoid $A_i$ and may meet the opposite frontier.

For example, in the left box of Figure~\ref{fig:tree}, the flip that replaces the center by the leaves changes $(o_0,o_1,o_2)$ from $(\own,\oth,\oth)$ to $(\oth,\own,\own)$.
The branches $\{a\}$ and $\{b,c\}$ can both have permission after the flip because their ports are nonadjacent.

If ports $i$ and $j$ are adjacent in $H$, the situation is different.
Whenever the set has permission to meet $A_i$, the permission at the split for $j$ must belong to the side containing $X_i$.
That side lies outside $X_j$, so at every state of a shortest sequence we have
\begin{equation}\label{eq:allowed}
  ij\in E(H)\ \text{ and }\ o_i=\own
  \quad\Longrightarrow\quad o_j=\oth .
\end{equation}
This rule applies in both directions along each edge.
Independence prevents the set from meeting both frontiers at once.
To prove~\eqref{eq:allowed}, we must also rule out assigning $\own$ to both ports when the current set meets neither frontier.

We first show why $o_i=o_j=\own$ is impossible.
By~\eqref{eq:opposite}, the frontier opposite $X_i$ contains $A_j$, so the permission at $i$ forces the current set to avoid $A_j$.
For the same reason, it avoids $A_i$.
Neither branch can lose permission at the next flip, since the set must meet the frontier of a branch immediately before that branch loses permission.
Neither could have gained permission at the preceding flip, since the set would then meet the corresponding frontier now.
Repeating the argument forward and backward shows that both symbols persist throughout the sequence.
For each of the two splits, every state would therefore avoid both frontiers, in which case we would have assigned $\neu$.

The remaining possibility is $o_i=\own$ and $o_j=\neu$.
In this case, every state avoids the frontier opposite $X_j$, including $A_i$.
Yet assigning $\own$ to $X_i$ requires at least one state in the interval to meet $A_i$.
This contradiction proves~\eqref{eq:allowed}.

\section{Computing the tables}\label{sec:dp}

We choose one tree edge, called the \emph{root edge}, at which to combine the final two tables.
For example, if we choose the edge incident with $h$ in Figure~\ref{fig:tree}, the computation starts in the right box.
There we combine the tables for $\{b\}$ and $\{c\}$ to obtain the table for $\{b,c\}$.
In the left box, we combine this table with the one for $\{a\}$ to obtain a table for all three leaves.
At the root edge, we pair the table for the leaves with the one for $\{h\}$.

On each side of the root edge, we work from the leaves toward that edge.
At each internal node, we call the branch leading toward the root edge the \emph{outside} and assign it port $0$.
The other two branches are the \emph{children}, at ports $1$ and $2$.
Their leaf sets $X_1$ and $X_2$ have already been processed.
We use their tables to compute the table for the \emph{parent} part $X=X_1\cup X_2$.
The outside is $X_0=V\setminus X$.
If the root edge is the whole tree, both sides are single vertices and no internal node is needed.

\subsection{One vertex}

When $X=\{v\}$, the frontier consists of $v$ alone.
A single bit records whether $v$ belongs to the current independent set.
The bit is $0$ for the empty local state and $1$ for $\{v\}$.
Under $\oth$ or $\neu$, the set must avoid the frontier, so $v$ must be absent and its bit must be $0$.
Under $\own$, both bit values are allowed, and an internal flip changes the bit in either direction at a cost of $1$.

To compute $F_{\{v\}}(o,k)$, we first determine the bit values required by the $k$ partial flips.
If $o=\neu$ and $k>0$, the entry is impossible because an idle split has no crossings.
Otherwise, each partial flip that leaves $\own$ changes the bit from $1$ to $0$, and each one that enters $\own$ changes it from $0$ to $1$.

The initial bit is $1$ if $v\in I$ and $0$ otherwise.
Before each partial flip, we compare the current bit with the required starting value and use one internal flip if they differ.
After the last partial flip, or immediately if $k=0$, we use the same rule to reach the bit prescribed by membership in $J$.
We set the entry to $+\infty$ if a permission is violated or if the number of internal flips plus $k$ exceeds $L$, as in Section~\ref{sec:requirements}.

This procedure minimizes the number of internal flips because the bit at each end of an interval is fixed by $I$, $J$ or a partial flip.
Equal endpoint bits require no internal flip, whereas unequal bits require at least one.
Whenever the entry is feasible, the procedure meets this lower bound in every interval.

For the center $h$ of the star in Figure~\ref{fig:star}, the bit starts and ends at $0$.
With $(o,k)=(\own,1)$, the partial flip must remove $h$, so we need one internal flip to set the bit to $1$ beforehand.
Thus $F_{\{h\}}(\own,1)=1$.
Since a count of $k$ requires us to inspect $k+1$ intervals, computing all entries for one leaf takes $O((L+1)^2)$ time.

\subsection{The contribution of a flip to the three branches}\label{sec:grid}

At a node with label $H$, a flip may affect one or more of the three parts $X_0,X_1,X_2$.
If it affects at least two parts, then for each of them the flip also changes vertices outside that part.
It therefore contributes one partial flip to each participating part.
A flip confined to a single child is already included in that child's internal cost.

When a flip changes both children but no vertex outside $X$, the two partial flips combine into one internal flip of $X$.
When it changes all three parts, the two child changes together form a partial flip of $X$, which we will later combine with the change outside $X$.
In this way, we count a flip at the first combination that contains its entire set of changed vertices.

Two facts link the outside branch to the parent part $X$.
First, its permission is the complement of the permission for $X$, since these are the two sides of the same split.
Second, the frontier $A_X$ of $X$ consists of the child frontiers at ports adjacent to $0$.
This is~\eqref{eq:opposite} applied to port $0$,
\begin{equation}\label{eq:parent}
 A_X=\bigcup_{j\in\{1,2\}:\,0j\in E(H)} A_j .
\end{equation}

\subsection{Choosing which partial flips occur together}

The two child tables give costs for prescribed numbers of partial flips.
To combine these costs, we need to determine which partial flips can occur together and in what order.
We use three counters $k_0,k_1,k_2$, initially $0$, where $k_i$ counts the partial flips already used at port $i$.
The counter $k_0$ also counts the partial flips of $X$, since each crossing of the split $(X,X_0)$ contributes one partial flip to each side.

Table~\ref{tab:steps} lists the four ways to advance the counters.
Here, $P$ is the set of ports whose parts change in one flip.
The cost column counts only the new internal flips of $X$.
\begin{table}[htbp]
\centering
\caption{The four ways a flip can involve two or more branches. A flip involving the outside (port $0$) is counted later.}
\label{tab:steps}
\smallskip
\begin{tabular}{@{}cccl@{}}
\toprule
Ports $P$ & Increase in $(k_0,k_1,k_2)$ & Cost & Change recorded for $X$\\
\midrule
$\{1,2\}$   & $(0,1,1)$ & 1 & Internal flip using both children\\
$\{0,1\}$   & $(1,1,0)$ & 0 & Partial flip using child 1\\
$\{0,2\}$   & $(1,0,1)$ & 0 & Partial flip using child 2\\
$\{0,1,2\}$ & $(1,1,1)$ & 0 & Partial flip using both children\\
\bottomrule
\end{tabular}
\end{table}

In the left box of Figure~\ref{fig:tree}, the flip replacing $h$ by $a,b,c$ uses the last row of Table~\ref{tab:steps}, so all three counters advance from $0$ to $1$.
The first row is impossible at this node because ports $1$ and $2$ have no label edge.
A change involving both leaf branches can be connected only if $h$ also changes.

\paragraph{Allowed steps.}
For each triple of initial permissions $\mathbf{o}=(o_0,o_1,o_2)$, we consider a grid of points
\[
           \mathbf{k}=(k_0,k_1,k_2)\in\{0,\ldots,L\}^3.
\]
At a point $\mathbf{k}$, port $i$ has permission $o_i$ if $k_i$ is even and $\bar o_i$ if $k_i$ is odd.
Thus the counters tell us all three current permissions, regardless of the order of earlier steps.
We keep a point only if these permissions satisfy~\eqref{eq:allowed} on every label edge and every idle port has counter $0$.

A step from Table~\ref{tab:steps} may go from one retained point to another provided that the graph $H[P]$ is connected.
For two ports, this means that they share a label edge.
For three ports, it holds because the label is a triangle or a path.
A step that uses an idle port would increase its counter and so cannot lead to a retained point.

\paragraph{Minimum cost of matching the partial flips.}
For fixed $\mathbf{o}$, let $D_{\mathbf{o}}(\mathbf{k})$ be the minimum total cost of an allowed path from the origin $(0,0,0)$ to $\mathbf{k}$.
We initialize all costs to $+\infty$ and, if the origin is retained, give it cost $0$.

Every step increases at least one counter and decreases none, so we can process the grid points either in increasing order of $k_0+k_1+k_2$ or in lexicographic order, as the code does.
By the time we process a point, we have considered all steps leading into it and therefore know its minimum cost.
From a point of cost $d$, an allowed step of cost $e$ gives a path of cost $d+e$ to its destination.
We update the destination's cost only if this path is cheaper than the best one found so far.

\paragraph{Adding the child costs.}
A path through the grid specifies which partial flips to perform together.
We also need finite entries in both child tables to ensure that each child can supply its partial flips and reach its target set.

To compute $F_X(o,k)$, we require the outside to start with permission $\bar o$ and end with count $k$.
For each pair of child entries, we add the two internal costs to the minimum grid cost for their permissions and counts.
The grid counts the flips shared by the children and completed at this node, while each child counts flips confined to its own branch.
Taking the minimum over the pairs gives
\begin{equation}\label{eq:merge}
 F_X(o,k)=\min_{o_1,o_2,k_1,k_2}
 \left\{ D_{(\bar o,o_1,o_2)}(k,k_1,k_2)
        +F_{X_1}(o_1,k_1)+F_{X_2}(o_2,k_2)\right\}.
\end{equation}
As at a leaf, we replace the result by $+\infty$ if $F_X(o,k)+k>L$.
A value of $+\infty$ in either child table or in the grid excludes that combination.

\subsection{Correctness of the table recurrence}

The next lemma establishes the two requirements from Section~\ref{sec:requirements}. It shows that the costs in the tables are attainable and that the restrictions on partial flips and permissions preserve an optimal solution.

\begin{lemma}\label{lem:compose}
For every part $X$, the following statements hold.
\begin{enumerate}
\item If $F_X(o,k)$ is finite, there exists a local sequence on $X$ with initial permission $o$, exactly $k$ partial flips and exactly $F_X(o,k)$ internal flips.
\item If a shortest sequence on the full graph projects onto $X$ with initial permission $o$, $k$ partial flips and $c$ internal flips, then $F_X(o,k)\le c$.
\end{enumerate}
\end{lemma}

\begin{proof}
We prove both statements by induction from the leaves toward the root edge.
The calculation for a single vertex establishes the base case.
At an internal node, we assume that both statements hold for each child and prove them for $X=X_1\cup X_2$.

\smallskip
\noindent\emph{1. Constructing a sequence from a finite entry.}
For a finite entry $F_X(o,k)$, we choose a pair of child entries attaining the minimum in~\eqref{eq:merge} and a path attaining the corresponding grid cost.
By the induction hypothesis, each child has a local sequence realizing its chosen entry.

We construct a sequence on $X$ by following the grid path from the origin to its endpoint.
At each grid step, we advance each participating child's sequence up to its next partial flip by performing the intervening internal flips.
We then perform the partial flips of the participating children together as a single step on $X$.
After the final grid step, we perform any remaining internal flips in the two children.
A flip confined to one child remains internal to $X$ because its changed vertices stay connected and the outside counter stays fixed.

Each child's final counter equals the number of partial flips in its sequence.
The construction therefore uses every step of each child sequence in order, starting at $I\cap X$ and ending at $J\cap X$.

We check three properties of the resulting list of states.

\smallskip
\noindent\emph{Independence and permission.}
The states in each child are independent by induction.
If their ports are nonadjacent, there are no edges between the children.
If the ports are adjacent, rule~\eqref{eq:allowed} allows the combined set to meet at most one of the child frontiers.
The rule holds before and after every grid step, and it continues to hold during internal flips in either child because these preserve permissions.
Consequently, every state on $X$ is independent.

If $X$ has permission $\oth$ or $\neu$, port $0$ has permission $\own$ or $\neu$, respectively.
No neighbor of port $0$ can then have permission $\own$ by~\eqref{eq:allowed}.
The state thus avoids every frontier in the union~\eqref{eq:parent}, so it avoids $A_X$ as required.

\smallskip
\noindent\emph{A step without the outside.}
If $0\notin P$, the two child ports must be adjacent.
Each connected component of the change in each child meets its frontier.
The complete join connects all these components, just as in Section~\ref{sec:normal}.
The permission of $X$ stays fixed because $k_0$ does not change.
The step is therefore an internal flip of $X$ and has cost $1$.

\smallskip
\noindent\emph{A step involving the outside.}
If $0\in P$, at least one child also participates.
We have to show that the change retained inside $X$ meets both requirements for a partial flip.
First, every component of the change inside $X$ must meet $A_X$.
To see why, consider a component of the change within a participating child $i$.
If $i$ is adjacent to $0$, the component already contains a vertex of $A_i\subseteq A_X$.
Otherwise, connectedness of $H[P]$ forces the other child to participate and to be adjacent to both $i$ and $0$.
The complete join then connects the component to a changed frontier vertex of that child, which belongs to $A_X$.

Second, we must check which of the two successive states meets $A_X$.
Since $H[P]$ is connected, some participating child $i$ is adjacent to port $0$.
The permissions at $i$ and $0$ must be opposite before and after the step.
Indeed, two $\own$ permissions are forbidden by~\eqref{eq:allowed}, and two $\oth$ permissions would both switch to $\own$.
Thus the permission at $i$ agrees with that of $X$.
In the state where $X$ has permission $\own$, the child's partial flip requires the set to meet $A_i$ and hence also $A_X$.
In the other state, the set avoids $A_X$, as we proved above.
This step is a partial flip of $X$ and has cost $0$ because it will be counted when the two sides of the split are combined.

The grid thus counts exactly the new internal flips of $X$.
Adding the internal flips of each child gives precisely the value in~\eqref{eq:merge}, proving the first statement.

\smallskip
\noindent\emph{2. Following a shortest sequence through the grid.}
For a shortest sequence on the full graph, the permissions assigned in Section~\ref{sec:permit} satisfy~\eqref{eq:allowed} by Section~\ref{sec:ports}.
For each flip involving at least two parts, let $P$ consist of the ports of those parts.
If $H[P]$ were disconnected, there would be no graph edge between parts in different components of $H[P]$, so the changed vertices could not be connected.
Each participating part contributes a partial flip, and the successive sets $P$ therefore trace an allowed grid path.

A flip entirely outside $X$ disappears when we project onto $X$.
A flip confined to a child is internal to that child.
Among the flips on the grid path, exactly those omitting $0$ are internal to $X$.
Thus the number $c$ of internal flips in the projection is the sum of the two projected child costs and the cost of this path.
By induction, each child entry costs at most its projected cost, and the minimum grid cost is at most the cost of this path.
It follows from~\eqref{eq:merge} that $F_X(o,k)\le c$.
Since $c+k\le L$, the algorithm retains this entry.
\end{proof}

\subsection{The final combination}\label{sec:root}

Once the tables for the two sides $X$ and $Y$ of the root edge are available, the minimum number of flips from $I$ to $J$ is
\begin{equation}\label{eq:root}
  \min_{\substack{o\in\{\own,\oth,\neu\}\\0\le k\le L}}
    \left\{F_X(o,k)+F_Y(\bar o,k)+k\right\}.
\end{equation}
The two table entries count internal flips on opposite sides.
The last term counts the $k$ crossings, once each.

Indeed, by the first part of Lemma~\ref{lem:compose}, any finite pair of entries in~\eqref{eq:root} gives two local sequences.
Their initial permissions are complementary and their numbers of partial flips agree, so Section~\ref{sec:pair} combines them into a sequence of the stated length.
Conversely, projecting a shortest sequence onto both sides gives one of the pairs of indices in~\eqref{eq:root}.
By the second part of the lemma, its two table costs are no greater than the corresponding internal costs of the shortest sequence.
The minimum is therefore attained and is optimal.

For the star, with $X=\{h\}$, $Y=\{a,b,c\}$ and one crossing, we obtain
\[
 \underbrace{F_X(\own,1)}_{1}
   +\underbrace{F_Y(\oth,1)}_{0}+1=2.
\]
In the right box of Figure~\ref{fig:tree}, the additions of $b$ and $c$ combine into one partial flip.
In the left box, we combine that partial flip with the addition of $a$.
At the root edge, the removal of $h$ completes the flip, so we count the entire exchange just once.

\subsection{Recovering the flips and bounding the running time}

For each finite entry at an internal node, we store a pair of child entries attaining the minimum in~\eqref{eq:merge}.
Starting with a minimizing pair in~\eqref{eq:root}, we follow these records toward the leaves.
This identifies one entry for each part and gives the initial permissions and final counters for each grid we need.

We rerun each selected grid once, recording a predecessor that attains the minimum cost at every reachable point except the origin.
Tracing these predecessors backward from the final point and reversing the order of the steps gives a minimum-cost path.
We then construct the local sequences from the leaves upward as in Lemma~\ref{lem:compose} and pair the partial flips at the root edge.
Applying the resulting flips to $I$ yields every intermediate independent set and ends at $J$.

For a fixed triple of initial permissions, one grid has at most $(L+1)^3$ points.
Each point has at most four possible next steps.
On a word RAM, each counter and each finite cost fits in a word of $O(\log n)$ bits.
The apparent minimization over child counts in~\eqref{eq:merge} requires no additional search.
When a point $(k_0,k_1,k_2)$ is reached with its final cost, we read the two child entries and update just the entry $F_X(\bar o_0,k_0)$.
This takes constant time per point.
There are $3^3$ triples of initial permissions per node and $n-2$ internal nodes, so the grids take $O(n(L+1)^3)$ time in total, including reconstruction.
The leaf calculations take $O(n(L+1)^2)$ time.

The selected local sequence at each part has at most $L$ steps.
Even if each step copies an entire $n$-bit set, assembling all these sequences takes $O(n^2(L+1))$ time.
Since $L\le n$ and constructing the tree takes $O(n^4)$ time, the total is $O(n^4)$.
For disconnected graphs, the sum of the fourth powers of the component sizes is at most $n^4$.
The combined output has at most $n+1$ sets and takes $O(n^2)$ time to write.
This completes the proof of Theorem~\ref{thm:main}.

\section{Extension to split trees with larger labels}\label{sec:wide}

The tree constructed in Section~\ref{sec:build} has three ports at each internal node, hence three counters in each grid.
A graph outside the distance-hereditary class may require more ports.
If we are given a split tree for such a graph, we can still use the same table for each part.
What grows is the grid needed to combine the tables at one node.

\begin{theorem}[Given a split tree]\label{thm:wide}
Suppose a connected $n$-vertex graph is given by a split tree with $O(n)$ internal nodes and at most $d$ ports per label, where $d\ge 3$.
For two independent sets $I,J$ and $L=|I\sym J|$, the grid computation takes $2^{O(d)}n(L+1)^d$ time and permits reconstruction of a shortest sequence.
\end{theorem}

\begin{proof}
At a node with $s$ ports, we use $s$ counters, one for the outside and one for each of the $s-1$ children.
The permissions must satisfy~\eqref{eq:allowed} on every edge of the label $H$.
An allowed step uses a set $P$ of at least two non-idle ports such that $H[P]$ is connected.
It increases each participating counter by $1$ and costs $1$ if $P$ omits the outside and $0$ otherwise.
For each candidate endpoint, we add the $s-1$ child costs at the final counts to the minimum cost of reaching that endpoint.
Each child cost enters the sum only once, regardless of the number of steps in the path.

The only new issue in Lemma~\ref{lem:compose} is that a path connecting two participating ports may now pass through several others.
Along each label edge on such a path, every changed component in one child is joined to every changed component in the next child by the complete join between their frontiers.
When the outside is absent, these paths connect the whole change.
When the outside participates, we follow a path in $H[P]$ from each participating child to port $0$.
The last child before port $0$ has its frontier contained in the parent frontier, so every component of the change inside the parent meets that frontier.
The permission argument still needs only one participating neighbor of port $0$.
The projection of a shortest sequence still gives an allowed path, as in the second part of Lemma~\ref{lem:compose}.

There are at most $3^s$ initial permission assignments, $(L+1)^s$ grid points per assignment and $2^s$ candidate subsets per point.
Testing a subset and adding child costs take time polynomial in $s$.
Since $s\le d$, the factors depending on $s$ apart from the grid size are absorbed by $2^{O(d)}$.
Summing over the nodes yields the stated bound.

To reconstruct the sequence within the same time bound, we represent a change by a list of its vertices with pointers to both ends.
In the selected solution, each child list is used only once, so we can concatenate the disjoint lists of participating children in constant time per child.
Only at the root do we write full independent sets, in $O(n(L+1))$ time.
\end{proof}

\paragraph{Relation to split-width.}
The usual split decomposition uses labels that are cliques, stars or \emph{prime} graphs~\cite{gioan,ducoffe}.
A prime graph here has no split with at least two vertices on each side.
The parameter called \emph{split-width} bounds the size of the prime labels while allowing arbitrarily large cliques and stars.

Clique and star labels with more than three ports can always be replaced by several three-port labels.
For a large clique, we group two ports into a new branch and attach a triangle whose other two ports lead to the original branches.
For a large star, we group two leaf ports in the same way, attaching a three-port path with its center facing the old star.
Each replacement preserves the path test and decreases the size of the large label by one.
Repeating this on a tree of linear size still gives a tree of linear size, since each original tree edge contributes to at most two label sizes.
Thus for split-width $w$, we may take $d=\max\{3,w\}$.
With a supplied split tree, the running time is polynomial for every fixed $w$, although the exponent depends on $w$.

\section{Implementation checks and scope}\label{sec:scope}

\subsection{Checking the algorithm on small graphs}\label{sec:checks}

Our open-source implementation (see \hyperref[fn:code]{footnote~\ref*{fn:code}}) computes shortest sequences on distance-hereditary graphs as in Theorem~\ref{thm:main}.
We compared the lengths of the sequences it returns with the exact distances computed by two exhaustive searches.
On small graphs, we can compute these distances by exploring the reconfiguration graph defined in Section~\ref{sec:intro}.
Starting with $I$, we list all sets reachable in one flip, then all newly reached sets at distance two, and so on.
In this \emph{breadth-first search}, the first level at which $J$ appears gives its minimum distance from $I$.

The two searches differ in how they generate the neighbors of an independent set $S$.
One method tries every other independent set $T$ and tests whether $G[S\sym T]$ is connected.
The other tries every nonempty vertex set $D$ with $G[D]$ connected and keeps $S\sym D$ if that set is independent.
Neither method uses the split tree.

The tests cover all 99 connected distance-hereditary graphs on three through six vertices, counting graphs that differ only in vertex names as the same graph.
For each graph, we tested every unordered pair of distinct independent sets.
The algorithm agreed with both searches on all $10{,}819$ pairs.
A separate check verified the endpoints of every sequence it returned, confirmed that each set was independent and tested that every change was nonempty and connected.
We counted the $1{,}420$ pairs with identical endpoints separately and excluded them from the comparison.

\subsection{The role of the move rule}

In Theorem~\ref{thm:main}, the size of the independent set may vary, and a single flip may replace several vertices at once.
Two examples on the path $1$--$2$--$3$--$4$ show why these features of the rule matter.

\paragraph{Keeping the size of the set fixed.}
We can go from $\{1\}$ to $\{4\}$ in two flips by removing $1$ and then adding $4$.
If every intermediate set must have size one, each flip replaces a vertex by a neighbor, since the two vertices involved must be connected.
Reaching $\{4\}$ now takes three flips, exceeding the upper bound $|I\sym J|=2$ from~\eqref{eq:budget}.
More generally, when two partial flips are paired under a fixed size constraint, the net change in set size on one side must cancel the net change on the other.
Our two table indices do not record these changes.

\paragraph{Replacing one vertex by a neighbor.}
Under the rule called \emph{token sliding}, each move replaces a single vertex in the set by a neighbor outside the set, preserving independence.
On the same path, consider
\[
 \{2,4\}\ \longrightarrow\ \{1,4\}\ \longrightarrow\ \{1,3\}.
\]
Both vertices of the initial set must be replaced, so these two slides are optimal.
For the split with sides $\{1,2\}$ and $\{3,4\}$, the frontiers are $\{2\}$ and $\{3\}$.
The first slide removes $2$ and the second adds $3$, although neither slide crosses the split.
Combining the slides as in Lemma~\ref{lem:handoff} would give one connected flip on all four vertices.
Token sliding rules out precisely this combination because it would replace two vertices at once.

\section*{Acknowledgements}
OpenAI's GPT 6.3 Astra assisted with developing and checking the proof and algorithm, producing and testing the companion code, locating references, and drafting and editing the manuscript. This work was supported in part by a grant of access to OpenAI models through the ChatGPT for Academic Researchers program.

\small
\bibliographystyle{plain}
\bibliography{references}
\end{document}